\pdfoutput=1
\documentclass[cameraready,fleqn,10pt]{JLA_article}

\usepackage{fancyhdr}
\usepackage[english]{babel}
\usepackage{subcaption}
\usepackage{array}
\usepackage{booktabs}
\usepackage{soul}
\usepackage{hyperref}
\usepackage{amsmath}

\hypersetup{colorlinks=true,
  urlcolor=blue,
  linkcolor=black,
  citecolor=black,
  pdftitle={Agreement and Run-to-Run Stability of LLM-Generated Programming Skill Profiles: An Exploratory Study},
  pdfauthor={Rubaiya Tarannum Mrittika, Md. Saif Mahamud, Anika Tabassum, Marzan Binte Abid, Md. Fahim Arefin}}

\PaperTitle{Agreement and Run-to-Run Stability of LLM-Generated Programming Skill Profiles: An Exploratory Study}

\Authors{Rubaiya Tarannum Mrittika\textsuperscript{1}, Md. Saif Mahamud\textsuperscript{2}, Anika Tabassum\textsuperscript{3}, Marzan Binte Abid\textsuperscript{4}, Md. Fahim Arefin\textsuperscript{5}}
\affiliation{\textsuperscript{1}Email: \href{mailto:rubaiyatarannum-2021411225@cs.du.ac.bd}{rubaiyatarannum-2021411225@cs.du.ac.bd} Address: Department of Computer Science and Engineering, University of Dhaka, Dhaka 1000, Bangladesh. ORCID iD: \url{https://orcid.org/0009-0005-2394-9141}}
\affiliation{\textsuperscript{2}Email: \href{mailto:mdsaif-2021011210@cs.du.ac.bd}{mdsaif-2021011210@cs.du.ac.bd} Address: Department of Computer Science and Engineering, University of Dhaka, Dhaka 1000, Bangladesh. ORCID iD: \url{https://orcid.org/0009-0004-4905-7566}}
\affiliation{\textsuperscript{3}Email: \href{mailto:anika-2019417844@cs.du.ac.bd}{anika-2019417844@cs.du.ac.bd} Address: Department of Computer Science and Engineering, University of Dhaka, Dhaka 1000, Bangladesh. ORCID iD: \url{https://orcid.org/0009-0008-3697-0304}}
\affiliation{\textsuperscript{4}Email: \href{mailto:marzan.abid@gmail.com}{marzan.abid@gmail.com} Address: Department of Computer Science and Engineering, University of Dhaka, Dhaka 1000, Bangladesh. ORCID iD: \url{https://orcid.org/0009-0000-9134-7613}}
\affiliation{\textsuperscript{5}\textit{Corresponding author} Email: \href{mailto:fahim@cse.du.ac.bd}{fahim@cse.du.ac.bd} Address: Department of Computer Science and Engineering, University of Dhaka, Dhaka 1000, Bangladesh. ORCID iD: \url{https://orcid.org/0000-0002-3413-4774}}

\Submitted{}
\Accepted{}
\Published{}
\Volume{}
\Number{}
\Pages{}
\Doi{}
\Notesname{Notes for Practice}
\note{Overall programming scores can hide differences across skills, so detailed learner profiles need reliable estimates.}
\note{In this exploratory study, LLM-generated skill profiles showed limited agreement with a DINA comparator, and some mastery decisions changed across repeated sessions.}
\note{Instructors should inspect supporting assessment evidence and uncertainty before using generated skill estimates to guide learner support.}

\Abstract{Learning analytics systems need reliable learner profiles to guide instructional support, but the agreement and consistency of large language model (LLM) skill estimates remain unclear. We compared three LLMs using first-attempt responses from 69 students to 64 programming problems across seven voluntary programming contests and a 12-skill Q-matrix. Each model generated mastery scores in five separate sessions, and the cell-wise medians were compared with aggregated DINA estimates for 720 student-skill pairs. DINA served as a model-based reference, not verified ground truth. Agreement was limited (Lin’s CCC = 0.277--0.354), with mean absolute errors of 13.18--14.58 percentage points. A constant DINA-median baseline had lower error (9.01), showing why simple baselines matter when mastery is imbalanced. Across repeated runs, 10--34\% of student-skill pairs crossed the 50\% mastery threshold. The results show disagreement and variation across runs under one prompting protocol, but do not establish diagnostic accuracy for either approach. Sparse and overlapping skill coverage also limits the interpretation of DINA profiles. Before using generated profiles to guide learner support, their uncertainty and accuracy need to be checked against independent evidence.

}

\begin{document}
\maketitle
\thispagestyle{fancy}

\section{Introduction}

Programming courses generate substantial data from programming tasks, submissions, and assessments \autocite{paiva2023progpedia}, which can support learning analytics and the identification of students’ learning difficulties. However, grades and overall scores provide limited information about specific programming skills. Students with similar overall performance may have different strengths and weaknesses, making fine-grained skill diagnosis important for understanding which skills students have or have not mastered and for providing targeted support.

Cognitive Diagnostic Models (CDMs) provide a way to estimate mastery of specific skills from assessment responses. Using a Q-matrix that links each problem to its required skills, CDMs can produce learner profiles that show mastery across individual programming skills. Such profiles provide more detailed learner information than an overall performance score and can support targeted learning interventions.

Recent studies have used Large Language Models (LLMs) for programming tasks such as code assessment, error identification, feedback generation, and hint generation \autocite{hellas2023exploring,kiesler2023exploring,phung2023generative,phung2025plan}, but their ability to infer mastery of predefined programming skills remains less explored. Reliable LLM-based diagnosis could provide learner-state information from programming data and complement learning analytics approaches. This raises the question of how well LLMs can diagnose fine-grained programming skills compared with a CDM-based reference.

To address these questions, this study investigates fine-grained programming skill diagnosis through three research questions:
\begin{itemize}[nosep]
    \item \textbf{RQ1:} How do DINA and G-DINA compare in model fit and convergence on programming contest data, and which model is suitable as a comparison reference for subsequent analysis?
    \item \textbf{RQ2:} To what extent can LLMs reproduce DINA-based skill mastery estimates, and how does their agreement compare with simple baselines?
    \item \textbf{RQ3:} How consistent are LLM-generated skill estimates across repeated runs and across different LLMs?
\end{itemize}
Using a programming-skill Q-matrix and first-attempt response data from student submissions, the study compares CDM-based and LLM-generated mastery profiles while treating the CDM as a comparison reference rather than an independently validated measure of true mastery.

\section{Background and Related Work}

Cognitive Diagnostic Models (CDMs) are statistical models that estimate learners' mastery of specific skills from assessment responses. They use a \textbf{Q-matrix} to represent the skills required by each item and a \textbf{Student Response Matrix} to estimate learners' mastery profiles across multiple skills \autocite{wang2024surveymodelscognitivediagnosis}.

Several CDMs have been developed for different assumptions about how skills contribute to item performance. The \textbf{DINA} model uses a conjunctive assumption, where all skills required by an item are needed for success, while accounting for guessing and slipping. The \textbf{G-DINA} model provides a more general formulation that can represent different effects of the required skills. These models have been applied in educational assessment to obtain fine-grained learner profiles.

CDMs have also been applied to programming education to diagnose specific programming skills. \textcite{garcia2025profiling} demonstrated the use of CDMs for fine-grained diagnosis in introductory programming, estimating students’ mastery across multiple programming-related attributes. \textcite{Huang2023} proposed a neural network-based cognitive diagnostic model for programming domains that incorporates students’ submitted source code and exercise difficulty to infer their knowledge mastery. Together, these studies illustrate the application of cognitive diagnostic approaches to representing students’ programming knowledge at a fine-grained level.

More recently, LLMs have been explored for educational assessment and cognitive diagnosis. \textcite{10916617} proposed LLM-CDM to use LLMs for knowledge-concept extraction and Q-matrix refinement, while \textcite{sonkar2024llmbasedcognitivemodelsstudents} investigated instruction-tuned LLMs as cognitive student models for reproducing specific misconceptions in algebra. Cognitive diagnosis concepts have also been applied to LLMs themselves: \textcite{zhao2025cds} used knowledge-component tagging and LLM-generated diagnoses of individual errors to guide targeted data synthesis, evaluating the approach by downstream benchmark gains rather than by the consistency of the diagnoses. These studies show the potential of LLMs for knowledge modelling, but do not directly address learners' mastery across a predefined set of programming skills.

Prior studies have explored CDM-based programming diagnosis and LLM-based cognitive modelling, but it remains unclear whether LLMs can reliably diagnose mastery across predefined programming skills. In particular, the consistency of LLM-generated skill profiles with CDM-based diagnosis has not been systematically established.

\section{Methods}

\subsection{Data Collection and Preprocessing}

We collected programming practice data from seven voluntary programming contests (Contest 1–7), comprising 69 unique undergraduate CSE students and 64 programming problems, with 23–65 students and 5–14 problems per contest. Participation in the practice contests was voluntary, and students did not participate in every contest. We collected source codes and verdict sequences for each student–problem pair and manually examined the codes to identify error sequences, which helped construct the Q-matrix and verify the data. Response matrices for DINA and LLMs used first-attempt verdicts only. Student identities were anonymized using unique identifiers (e.g., user 1, user 2). Students agreed that their anonymized practice submissions could be used for research. We did not seek formal ethical review because the study used only anonymized practice data that students provided voluntarily. As the LLMs were accessed through their public web interfaces (Section \ref{sec:3.4}), only the anonymized Q-matrix and binary response matrices (1/0/N/A) were entered; no names, student numbers, source code, or other identifying information were shared.

\subsection{Q-Matrix and Student Response Matrix Construction}

We defined a taxonomy of 12 programming skills (Table~\ref{tab:skills}) and mapped each programming problem to the skills required for its solution. The resulting Q-matrix (Table~\ref{tab:qmatrix}) represents the problem-skill relationship, where $q_{jk}=1$ if problem $j$ requires skill $k$, and $q_{jk}=0$ otherwise:

$$
Q=[q_{jk}]_{J\times K}, \qquad
q_{jk}=
\begin{cases}
1, & \text{if problem }j\text{ requires skill }k,\\
0, & \text{otherwise}.
\end{cases}
$$

Here, $J=64$ is the total number of unique problems and $K=12$ is the number of programming skills. Based on the submission verdicts, we constructed a separate student response matrix (Table~\ref{tab:srmatrix}) for each contest. Each matrix represents student performance in that contest, where $x_{ij}=1$ indicates an accepted solution on the first attempt, $x_{ij}=0$ indicates an attempted but not first-attempt-accepted solution, and problems a student did not attempt were treated as missing rather than incorrect:

$$
X=[x_{ij}]_{N\times J_c}, \qquad
x_{ij}=
\begin{cases}
1, & \text{if student }i\text{ solved problem }j\text{ on the first attempt},\\
0, & \text{if student }i\text{ attempted problem }j\text{ but did not solve it on the first attempt},\\
\texttt{N/A}, & \text{if student }i\text{ did not attempt problem }j.
\end{cases}
$$

Thus, seven contest-specific response matrices were constructed, while the Q-matrix provides the common skill representation across all contests.
The Q-matrix was validated through multiple rounds of review by programming
experts and instructors, who independently examined the problem-skill mappings
and refined disagreements through discussion.

\subsection{CDM-Based Skill Diagnosis}

DINA and G-DINA models were fitted separately for each of the seven contests using the \texttt{CDM} package in R \autocite{george2016r}. Before fitting, each response matrix was aligned with its corresponding Q-matrix. For each model, posterior mastery probabilities were obtained for every student-skill pair and expressed as percentages. Values were marked as missing (N/A) when the student attempted no problem in that contest that required the skill.

For each model, the seven contest-level mastery profiles were aggregated into a single profile per student across the 12 skills. Let $n_{ck}$ denote the number of problems requiring skill $k$ in contest $c$. The skill-specific contest weight was defined as

$$
w_{ck}=
\frac{\sqrt{n_{ck}}}
{\sum_{c'=1}^{C}\sqrt{n_{c'k}}},
$$

with $w_{ck}=0$ when $n_{ck}=0$. For student $i$ and skill $k$, only contests with valid mastery evidence were included:

$$
P_{ik}^{\mathrm{final}}=
\frac{\sum_{c\in C_{ik}}w_{ck}P_{ick}}
{\sum_{c\in C_{ik}}w_{ck}},
$$
where $C_{ik}$ contains the contests in which student i attempted at least one problem requiring skill $k$. Missing values were excluded from both the numerator and denominator, so they did not lower the final mastery estimate. The number of contributing contests was recorded as the evidence strength for each student-skill estimate.

We compared DINA and G-DINA using AIC, BIC, and CAIC. Lower values indicate better fit after accounting for model complexity. For the likelihood ratio test, the degrees of freedom were the difference in parameter counts.

Thus, information criteria assess fit and model complexity, while the LRT tests whether the additional parameters improve fit significantly. Given the small sample size relative to model complexity, we also recorded convergence within 1,000 iterations and the number of problems measuring each skill (Table~\ref{tab:skill_coverage}). The selected model served as a comparison baseline for the LLM analysis, not as a measure of true mastery.

\begin{table*}[t]
\centering
\scriptsize
\setlength{\tabcolsep}{2pt}
\renewcommand{\arraystretch}{0.85}

\begin{minipage}[t]{0.22\textwidth}
\vspace{0pt}

\caption{Programming Skill Categories ($S_1$-$S_{12}$)}
\label{tab:skills}

\centering
\begin{tabular}{|c|p{2.2cm}|}
\hline
\textbf{Skill} & \textbf{Name}\\
\hline
S1 & Syntax and Language Rules\\
S2 & Data Type Handling\\
S3 & Input Handling\\
S4 & Output Formatting\\
S5 & Logical Reasoning\\
S6 & Edge Case Awareness\\
S7 & String Handling\\
S8 & Loop Handling\\
S9 & Array Handling\\
S10 & Sorting\\
S11 & Algorithm Implementation\\
S12 & Performance Optimization\\
\hline
\end{tabular}

\end{minipage}
\hfill
\begin{minipage}[t]{0.20\textwidth}
\vspace{0pt}

\caption{Q-Matrix Representation}
\label{tab:qmatrix}

\centering
\begin{tabular}{|c|c|c|c|}
\hline
\textbf{Problem}&S1&S2&$\dots$\\
\hline
P1&1&0&$\dots$\\
P2&0&1&$\dots$\\
$\vdots$&$\vdots$&$\vdots$&$\ddots$\\
\hline
\end{tabular}

\vspace{0.3cm}

\caption{Student Response Matrix}
\label{tab:srmatrix}

\centering
\begin{tabular}{|c|c|c|c|}
\hline
\textbf{Student}&P1&P2&$\dots$\\
\hline
U1&1&0&$\dots$\\
U2&0&1&$\dots$\\
$\vdots$&$\vdots$&$\vdots$&$\ddots$\\
\hline
\end{tabular}

\end{minipage}
\hfill
\begin{minipage}[t]{0.53\textwidth}
\vspace{0pt}

\caption{Skill coverage: number of problems requiring each skill in each contest (from the Q-matrix).}
\label{tab:skill_coverage}

\centering
\setlength{\tabcolsep}{1.5pt}

\begin{tabular}{l*{7}{c}c}
\toprule
\textbf{Skill} & C1&C2&C3&C4&C5&C6&C7&\textbf{Total}\\
\midrule

S1 Syntax &14&5&5&6&12&10&12&64\\
S2 Data Type &14&5&5&6&3&10&12&55\\
S3 Input &13&5&5&6&12&10&12&63\\
S4 Output &10&5&5&6&12&10&12&60\\
S5 Logic/Math &13&5&5&6&12&9&12&62\\
S6 Edge Case &5&2&3&4&12&5&12&43\\
S7 String &4&0&1&0&0&2&4&11\\
S8 Loop &7&1&5&5&12&8&9&47\\
S9 Array &0&0&4&0&12&4&4&24\\
S10 Sorting &0&0&0&0&1&0&1&2\\
S11 Algorithm &0&1&3&6&11&1&5&27\\
S12 Performance &0&0&0&0&5&0&3&8\\

\midrule
Problems &14&5&5&6&12&10&12&64\\
Skills covered&8&8&10&8&11&10&12&12\\

\bottomrule
\end{tabular}

\end{minipage}

\end{table*}

\subsection{LLM-Based Skill Diagnosis and CDM Comparison}
\label{sec:3.4}

Three LLMs (GPT-5.5, Claude Opus 5.5, and Gemini 3.6 Flash) were evaluated using the
same Q-matrix and student response data used for CDM diagnosis. Each model
received the full Q-matrix and response matrices from all seven contests, where
unattempted problems were represented as N/A, defined in the prompt as not
attempted, with no further instruction on how to treat them. Using the prompt
shown in Table~\ref{tab:llm_prompt}, each model generated a mastery profile for
all 69 students across the 12 programming skills. We submitted the same prompt five times to each model in separate sessions through their web interfaces, using default settings from 23–25 September 2026. No previous outputs or external feedback were shared between runs. We used the median of the five outputs as the final mastery estimate and treated scores of 50\% or higher as mastered for categorical analysis. The complete prompt and Q-matrix are available in the \href{https://github.com/MdSaifMahamud/lak27-llm-skill-profiles}{supplementary materials}.

The final LLM profiles were aligned with the selected CDM profile by student and skill. Of the 828 possible student–skill pairs (69 × 12), 720 had usable DINA estimates; the remaining 108 were excluded because the student attempted no problem requiring that skill in any contest (S10: 44, S12: 26, S7: 16, S9: 15, S11: 4, S8: 3).

We measured continuous agreement overall and by skill using mean absolute error (MAE), mean bias (LLM minus DINA), and Lin’s concordance correlation coefficient (CCC). We classified scores of at least 50\% as mastery and used Cohen’s kappa ($\kappa$) to assess categorical agreement.
Since relatively few CDM estimates were classified as non-mastered, categorical agreement was treated as complementary to the continuous analysis.
To quantify uncertainty, 95\% confidence intervals for MAE and CCC were estimated using 2,000 student-level bootstrap resamples, sampling students with replacement along with their skill estimates. LLM differences were tested using paired bootstrap intervals from the same resampled students, with significance when intervals excluded zero. Agreement was also compared with three baselines: constant 100\%, constant DINA median, and each student’s proportion of correct responses on skill-related problems.

\begin{table}[htbp]
\centering
\caption{LLM prompting framework for skill mastery estimation.}
\label{tab:llm_prompt}
\renewcommand{\arraystretch}{1.2}
\begin{tabular}{p{0.22\linewidth} p{0.70\linewidth}}
\hline
\textbf{Prompt Component} & \textbf{Instruction} \\
\hline

\textbf{Role \& Input} &
Expert psychometrician/data analyst in educational data mining and
competitive programming. Given a Q-matrix (problem-skill requirements)
and response matrix (1 = correct on first attempt, 0 = attempted but not
correct on first attempt, N/A = not attempted). \\[0.2cm]

\textbf{Task} &
Analyze skill requirements and response patterns; estimate each student's
mastery across skills using an appropriate multi-attribute
psychometric/statistical approach. For failed multi-skill problems,
use performance on other problems sharing relevant skills to infer
likely deficiencies. \\[0.2cm]

\textbf{Output} &
Return CSV only, with students as rows, Q-matrix skills as columns, and
mastery estimates ranging from 0-100\% (0 = total novice,
100 = absolute mastery). \\

\hline
\end{tabular}
\end{table}

\subsection{LLM Reliability Analysis}
\label{sec:3.5}
For each LLM, run-to-run variation across the five runs was summarized by the
cell-wise standard deviation (SD) and interquartile range (IQR), and single-run
test-retest reliability by the intraclass correlation coefficient ICC(A,1) under a
two-way random-effects absolute-agreement model. The reliability of the five-run
median profile used as the final estimate was not tested. Diagnostic stability was
measured by the decision-change rate: the proportion of student-skill pairs whose
five run estimates included at least one score below 50\% and at least one score of
50\% or above ($\min_r M_{ir} < 50 \le \max_r M_{ir}$, where $M_{ir}$ is the
estimate from run $r$). Because these reliability measures do not require a DINA
estimate, they were computed on all 828 student-skill pairs, for which every LLM
produced an estimate in all runs. We measured consistency between models using MAE and CCC across all 828 pairs of median five-run profiles. Each run was also compared with DINA on the 720 pairs with available estimates.\\
Claude Opus 5.5 was used for language editing and technical support, including code debugging and figure style refinement. All analyses, interpretations, and final manuscript content were reviewed and verified by the authors.
\newpage

\section{Results}

\subsection{DINA vs. G-DINA: Selecting the Comparison Model}

DINA and G-DINA were fitted separately on the seven programming contest
datasets (23-65 students per contest) to select the CDM baseline for skill
diagnosis. Models were compared using AIC, BIC, and CAIC, where lower values
indicate better fit after accounting for complexity, and the likelihood ratio
test (LRT) was used to evaluate whether G-DINA's additional parameters provided
a significant improvement over DINA.

\begin{figure}[htbp]
    \centering
    
    \begin{minipage}{0.6\linewidth}
        \centering
        \includegraphics[width=\linewidth]{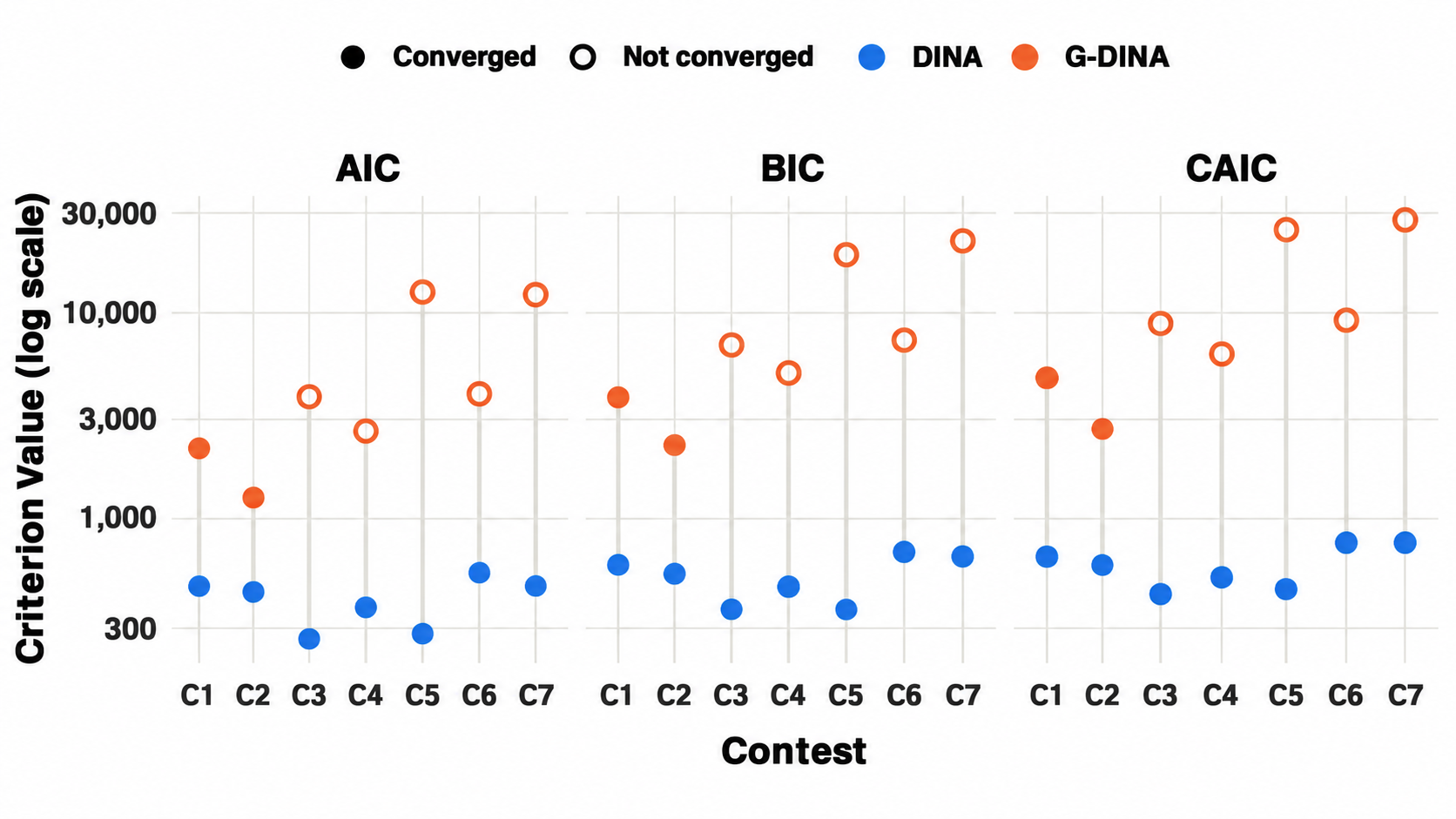}
        \caption{Model fit comparison between DINA and G-DINA across programming
        contests. Lower AIC, BIC, and CAIC values indicate better model fit after
        accounting for model complexity (logarithmic scale).}
        \label{fig:model_comparison}
    \end{minipage}
    \hfill
    \begin{minipage}[b]{0.35\linewidth}
        \centering
        \captionof{table}{Likelihood ratio test between DINA and G-DINA.}
        \label{tab:lrt}
        \resizebox{\linewidth}{!}{
        \begin{tabular}{cccc}
        \hline
        Dataset & $\chi^2$ statistic & $df$ & $p$-value\\
        \hline
        Contest-1 & 142.65 & 916  & 1.00\\
        Contest-2 & 14.75  & 406  & 1.00\\
        Contest-3 & 13.44  & 1782 & 1.00\\
        Contest-4 & 33.57  & 1140 & 1.00\\
        Contest-5 & 23.89  & 5992 & 1.00\\
        Contest-6 & 120.70 & 1756 & 1.00\\
        Contest-7 & 83.97  & 5736 & 1.00\\
        \hline
        \end{tabular}}
    \end{minipage}
    
\end{figure}

As shown in Fig. ~\ref{fig:model_comparison}, DINA achieved lower AIC, BIC, and CAIC values in all
contests. Although G-DINA showed higher log-likelihood values, it required far more parameters than DINA (453-6,083 vs. 47-103), which may cause overfitting when data are limited. Also, G-DINA did not reach convergence within 1,000 iterations in five contests, while DINA converged in every contest.

The LRT results in Table ~\ref{tab:lrt} showed no significant improvement from using G-DINA over DINA (all tests: p = 1.00). This suggests that the extra parameters in G-DINA did not provide additional value for these data. However, since G-DINA failed to converge in five contests, the results mainly reflect estimation difficulties rather than evidence that DINA is a better model. Therefore, DINA was chosen
as a more stable and simpler reference model. This model was used only as a
comparison baseline, not as the true answer, because each contest estimated up
to 12 skills from a limited number of problems (5-14 problems) with unequal
skill coverage. For example, S1-S5 were covered by 55-64 problems, while S10
and S12 were covered by only 2 and 8 problems, respectively.

\subsection{CDM vs. LLM - Can LLMs Reproduce CDM-Like Skill Profiles?}
\label{sec:rq2}

The same evidence and skill definitions as DINA were used to evaluate GPT-5.5, Claude Opus 5.5, and Gemini 3.6 Flash in order to address RQ2. Each LLM was
run five times independently, and the median student-skill estimate was used for analysis. Agreement on the 720 of 828 possible student-skill pairs with usable DINA estimates was evaluated using MAE, bias, Lin's CCC, and Cohen's $\kappa$.
 95\% confidence intervals were calculated using 2,000 student-level bootstrap resamples.

\begin{table}[htbp]
\centering
\caption{Agreement between DINA and LLM mastery estimates
($n=720$ student-skill cells). Values in brackets are 95\% bootstrap
confidence intervals.}
\label{tab:cdm_llm}
\begin{tabular}{lcccc}
\hline
Model & MAE $\downarrow$ & Bias & CCC $\uparrow$ & $\kappa$\\
\hline
GPT-5.5
&14.45 [12.93,16.04]
&+7.02
&0.326 [0.230,0.412]
&0.08\\

Claude Opus 5.5
&13.18 [11.95,14.41]
&--3.73
&0.354 [0.264,0.429]
&0.22\\

Gemini 3.6 Flash
&14.58 [13.03,16.23]
&+8.46
&0.277 [0.187,0.362]
&0.04\\

\hline
\multicolumn{5}{l}{\textit{Baselines}}\\
\hline
Constant (100\%)
&15.37&+15.37&0&0.00\\

Constant (DINA median)
&9.01&+3.46&0&0.00\\

Response rate
&25.86&--22.49&0.173&0.06\\

\hline
\end{tabular}
\end{table}

Table~\ref{tab:cdm_llm} shows limited reproduction of DINA at the student-skill
level, with MAE ranging from 13.18 to 14.58 and CCC from 0.277 to 0.354.
Claude Opus 5.5 achieved the lowest MAE, highest CCC, and smallest bias, but
differences among LLMs were small. Among six uncorrected paired comparisons
(three model pairs $\times$ MAE and CCC; Supplementary S4.14), only two
95\% confidence intervals excluded zero: lower MAE for Claude Opus 5.5 than
Gemini 3.6 Flash ($-1.40$ [$-2.70$, $-0.03$]) and higher CCC for GPT-5.5 than
Gemini 3.6 Flash ($+0.049$ [0.010, 0.094]). Neither remained significant after
Bonferroni correction for six tests. The larger Claude Opus 5.5 -- Gemini 3.6 Flash CCC
difference ($+0.078$ [$-0.0002$, 0.144]) was not significant, because the
highly correlated GPT-5.5 and Gemini 3.6 Flash profiles (CCC = 0.889) give a
narrower paired interval. Overall, no clear LLM ranking emerged; GPT-5.5 and
Gemini 3.6 Flash showed positive bias, while Claude Opus 5.5 slightly underestimated
mastery.
\begin{figure}[!ht]
    \centering
    \begin{subfigure}[t]{0.40\linewidth}
        \centering
        \includegraphics[width=\linewidth]{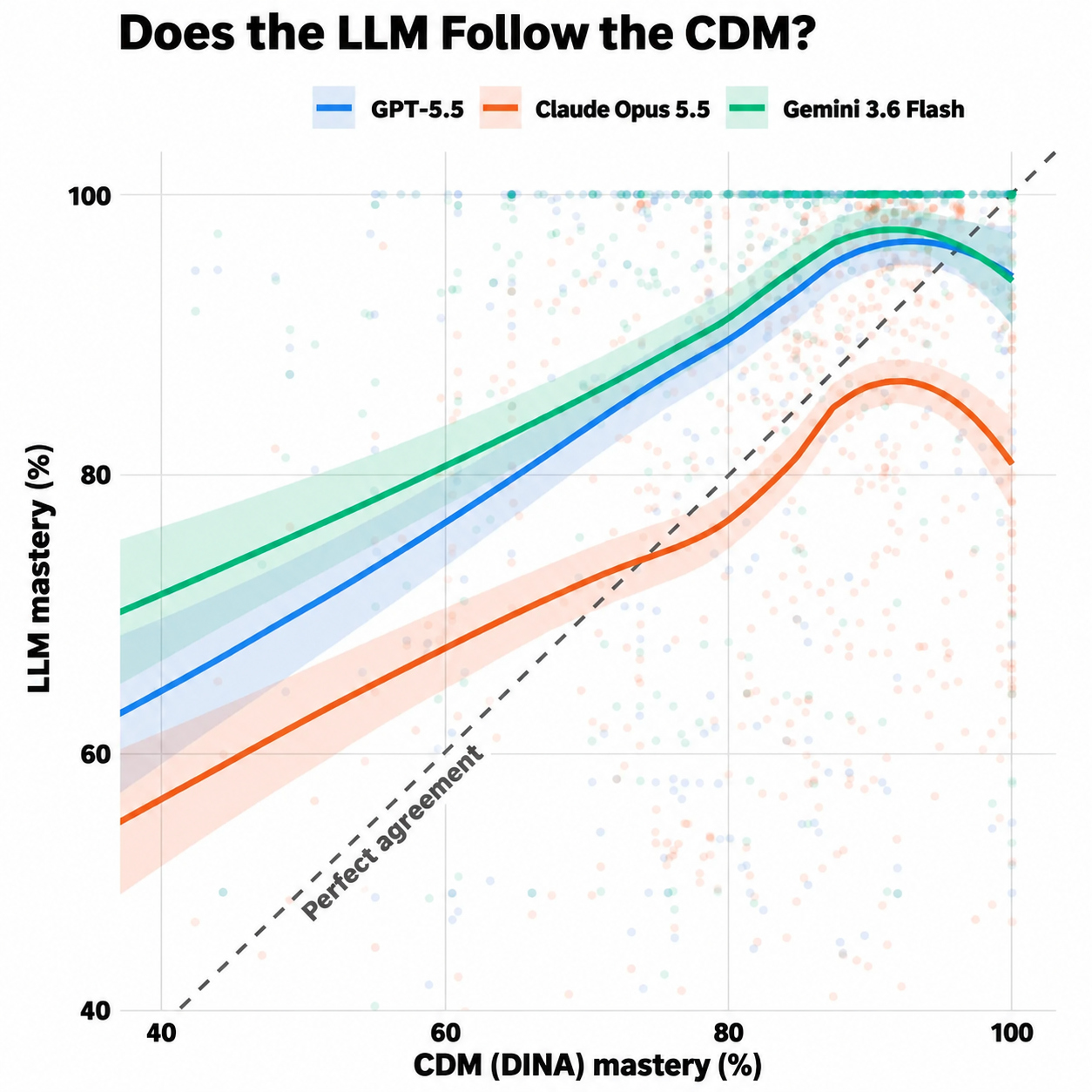}
        \caption{DINA--LLM agreement trends.}
        \label{fig:llm_dina_trend}
    \end{subfigure}
    \hfill
    \begin{subfigure}[t]{0.55\linewidth}
        \centering
        \includegraphics[width=\linewidth]{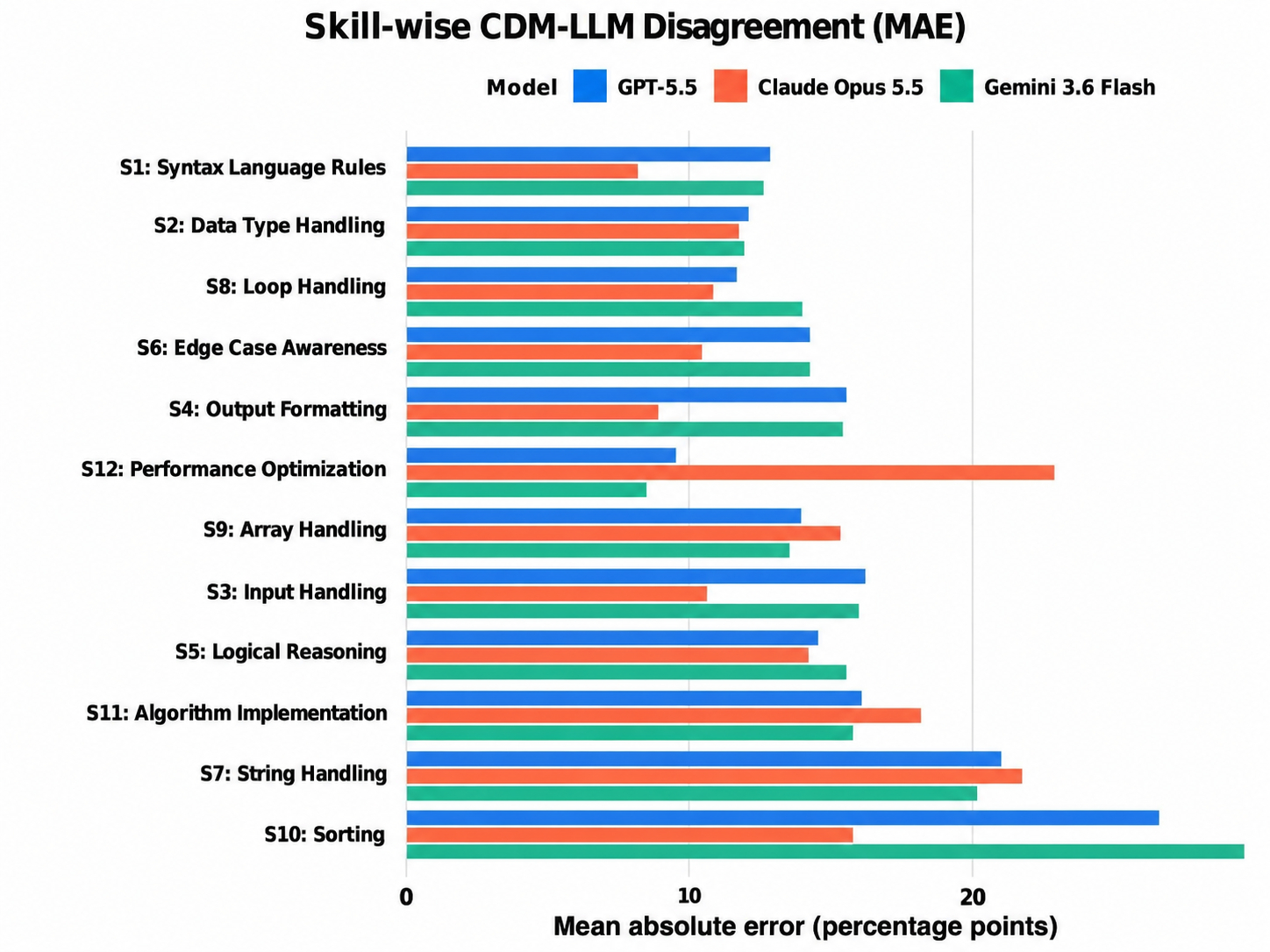}
        \caption{Skill-specific MAE.}
        \label{fig:skill_mae}
    \end{subfigure}

    \caption{Agreement between DINA and LLM mastery estimates:
    (a) relationship between DINA and LLM scores; (b) skill-specific MAE.}
    \label{fig:rq2_combined}
\end{figure}
DINA estimates were highly concentrated at the upper end (mean = 84.6, median = 88.1, SD = 12.8), with 41.4\% of cells above 90\% mastery and only 12 non-mastered cells. In paired bootstrap tests, only Claude Opus 5.5 had lower MAE than the constant-100\% baseline (15.37; difference $-2.19$, 95\% CI [$-3.81$, $-0.54$]); the differences for GPT-5.5 ($-0.92$ [$-1.92$, 0.16]) and Gemini 3.6 Flash ($-0.79$ [$-1.63$, 0.10]) were not significant. All LLMs had lower MAE than the response-rate baseline (25.86). However, the DINA-median constant baseline achieved lower MAE (9.01) than all LLMs, showing that low error can be obtained from the strong mastery imbalance without student-specific information; because this baseline uses the DINA distribution itself, it should be regarded as an optimistic benchmark. Nevertheless, LLMs showed
higher CCC (0.277-0.354) than the response-rate baseline (0.173; paired
differences $+0.104$ to $+0.182$, all 95\% CIs excluded zero), suggesting
some ability to capture student-level differences.

Figure~\ref{fig:llm_dina_trend} shows that all LLMs had a positive but weak
relationship with DINA and were not well calibrated. GPT-5.5 and Gemini 3.6 Flash
showed strong ceiling effects, assigning exactly 100\% mastery to 61\% and
52\% of the 720 pairs, respectively, while Claude Opus 5.5 did not produce exact
100\% scores in its median profile. Figure ~\ref{fig:skill_mae} illustrates that agreement varies by skill, with smaller mistakes for syntax, data types, and loops and larger errors for sorting and string handling. No LLM consistently performed best across all skills.

Binary agreement was also limited ($\kappa$ = 0.04-0.22). More generally, all agreement results are limited by DINA's mastery ceiling. With only 12 of 720 cells non-mastered, the measures are less informative. Thus, low agreement may partly reflect DINA rather than the LLMs, while high agreement does not guarantee accurate diagnosis.

LLMs captured general proficiency patterns but did not closely reproduce DINA mastery profiles. Their predictions showed calibration differences and varying errors across skills. Thus, LLM-based diagnosis is better viewed as a rough approximation than a replacement for cognitive diagnosis models.

\subsection{LLM vs. LLM: Reliability of LLM-Based Skill Diagnosis}
\label{sec:rq3}

Reliability was assessed using within-model consistency throughout five runs and between-model agreement across median profiles (Section ~\ref{sec:3.5}).

\begin{table}[t]
\centering
\caption{Reliability of LLM-generated mastery estimates across five runs
($n = 828$ student-skill pairs per model). SD and IQR are averaged over
pairs. Changes is the percentage of pairs with at least one run below 50\%
and at least one run at or above 50\%.}
\label{tab:llm_stability}
\small
\begin{tabular}{lcccc}
\hline
Model & SD$\downarrow$ & IQR$\downarrow$ & ICC(A,1)$\uparrow$ &
 Changes$\downarrow$\\
\hline
GPT-5.5       & 15.6 & 12.9 & 0.36  & 31\%\\
Claude Opus 5.5 & 18.7 & 24.3 & 0.26  & 34\%\\
Gemini 3.6 Flash    & \textbf{9.2} & \textbf{8.1} & \textbf{0.52}  & \textbf{10\%}\\
\hline
\end{tabular}
\end{table}

Table~\ref{tab:llm_stability} shows that single-run predictions had limited
reliability, particularly for GPT-5.5 and Claude Opus 5.5 (ICC(A,1) = 0.36 and
0.26). Gemini 3.6 Flash produced the most consistent estimates, with the lowest
variability (SD = 9.2), the highest single-run reliability (ICC(A,1) = 0.52),
and the smallest decision-change rate (10\%). Lower variability does not imply better diagnosis, and the ceiling effect alone does not explain it: GPT-5.5 had more exact-100\% cells (61\% vs. 52\%) but varied more across runs.\\
\begin{figure}[htbp]
    \centering
    \includegraphics[width=0.56\linewidth]{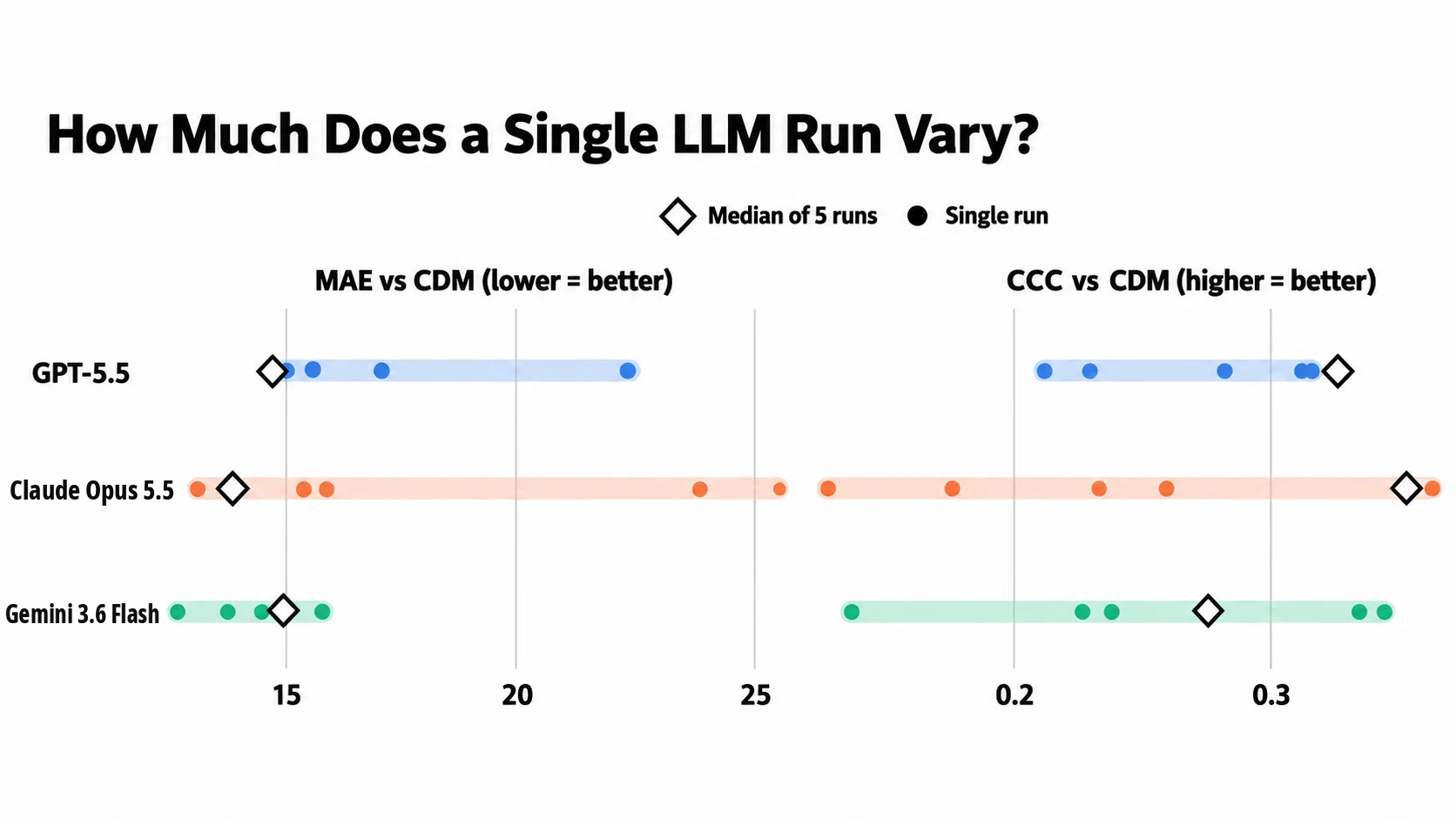}
    \caption{Variation of individual LLM runs compared with the CDM. Dots show the agreement of each single run with DINA; diamonds show the agreement of the cell-wise five-run median profile (Table~\ref{tab:cdm_llm}), which need not equal the median of the single-run values.}
    \label{fig:single_run}
\end{figure}
\begin{samepage}
Figure~\ref{fig:single_run} shows the variation among individual runs. Across
single runs, MAE ranged from 12.1 to 27.3 percentage points for Claude Opus 5.5
(bias $-26.9$ to $+8.3$), from 14.7 to 22.4 for GPT-5.5 (bias $-16.6$ to
$+10.0$), and only from 11.1 to 15.7 for Gemini 3.6 Flash (bias $+4.1$ to $+8.1$).
For Gemini 3.6 Flash, the median profile's bias ($+8.46$) exceeded that of every
single run, so aggregation moved its estimates further toward the ceiling.
\end{samepage}
Between-model comparisons showed similar but not identical profiles. GPT-5.5
and Gemini 3.6 Flash agreed strongly (CCC = 0.889, MAE = 3.1), whereas Claude Opus 5.5
agreed less with GPT-5.5 (CCC = 0.570) and Gemini 3.6 Flash (CCC = 0.543). GPT-5.5 and Gemini 3.6 Flash thus shared tendencies that did not converge toward DINA, whereas Claude Opus 5.5 agreed only moderately with either.

Overall, a single LLM response is unstable for fine-grained skill diagnosis.

\section{Discussion}
\label{sec:discussion}

For RQ1, DINA was selected based on its lower AIC, BIC, and CAIC values and convergence across all contests, although estimates from the two five-problem contests require caution. For RQ2, LLMs showed limited agreement with DINA but captured some differences beyond the response-rate baseline, with no significant differences among models after correction. For RQ3, single-run stability was low (ICC(A,1) = 0.26–0.52), with 10–34\% decision changes across runs. Gemini 3.6 Flash was the most stable, while Claude Opus 5.5 showed the closest agreement with DINA but greater variation. GPT-5.5 and Gemini 3.6 Flash also showed strong agreement (CCC = 0.889). The reliability of five-run median predictions was not evaluated.

\subsection*{Threats to Validity}

\begin{itemize}
\setlength{\itemsep}{0pt}

\item \textbf{Construct validity:} We created the Q-matrix manually using a defined set of skills. Some problems may not clearly match the skills, and limited skill coverage may affect the results.

\item \textbf{External validity:} The small number of students, problems, skills, and LLMs may limit how widely the findings apply.

\item \textbf{Evaluation validity:} LLMs were mainly compared with DINA, not with actual mastery labels. Therefore, the results show how closely LLMs match DINA, not how accurately they diagnose skills.

\item \textbf{Prompt dependence:} LLM results may change with different prompts, settings, or model versions. This study used only one prompt design.

\end{itemize}

Overall, LLMs can support cognitive diagnosis models but cannot yet replace them. While CDMs provide clear and interpretable skill profiles, LLM-based diagnosis needs further evaluation using independent learning outcomes.

\section{Conclusion}
\label{sec:conclusion}

This study explored whether LLM-generated programming skill profiles were consistent across runs and agreed with DINA. The profiles varied across sessions and showed limited agreement with DINA, partly due to sparse and overlapping skill coverage. These results suggest caution when using such profiles to support learners. Since individual skill profiles are not yet validated, future work should compare them with students’ later performance or instructor assessments before using them in teaching.

\section{Declaration}
\subsection{Author Contributions:} Mrittika and Mahamud led the research, including data collection, experimentation, and manuscript preparation. Tabassum and Abid contributed to writing and verification. Arefin provided methodological guidance, research direction, writing support, and supervision. All authors approved the final manuscript.
\subsection{Declaration of Conflicting Interest:} The authors declared no potential conflicts of interest with respect to the research, authorship, and/or publication of this article.
\subsection{Funding:} The authors declared no financial support for the research, authorship, and/or publication of this article.

\printbibliography

@article{garcia2025profiling,
  author  = {Garcia, Manuel B.},
  title   = {Profiling the skill mastery of introductory programming students: A cognitive diagnostic modeling approach},
  journal = {Education and Information Technologies},
  year    = {2025},
  volume  = {30},
  number  = {5},
  pages   = {6455--6481},
  doi     = {10.1007/s10639-024-13039-6}
}

@misc{sonkar2024llmbasedcognitivemodelsstudents,
      title={{LLM}-based Cognitive Models of Students with Misconceptions}, 
      author={Shashank Sonkar and Xinghe Chen and Naiming Liu and Richard G. Baraniuk and Mrinmaya Sachan},
      year={2024},
      eprint={2410.12294},
      archivePrefix={arXiv},
      primaryClass={cs.HC},
      doi={10.48550/arXiv.2410.12294},
      url={https://arxiv.org/abs/2410.12294}, 
}

@ARTICLE{10916617,
  author={Chen, Xin and Zhang, Jin and Zhou, Tong and Zhang, Feng},
  journal={IEEE Access}, 
  title={{LLM-CDM}: A Large Language Model Enhanced Cognitive Diagnosis for Intelligent Education}, 
  year={2025},
  volume={13},
  number={},
  pages={47165-47180},
  doi={10.1109/ACCESS.2025.3549309}}

@inproceedings{kiesler2023exploring,
  author    = {Kiesler, Natalie and Lohr, Dominic and Keuning, Hieke},
  title     = {Exploring the Potential of Large Language Models to Generate Formative Programming Feedback},
  booktitle = {2023 IEEE Frontiers in Education Conference (FIE)},
  pages     = {1--5},
  year      = {2023},
  publisher = {IEEE},
  address   = {College Station, TX, USA},
  doi       = {10.1109/FIE58773.2023.10343457}
}

@article{george2016r,
  author    = {George, Ann Cathrice and Robitzsch, Alexander and Kiefer, Thomas and Gro{\ss}, J{\"{u}}rgen and {\"{U}}nl{\"{u}}, Ali},
  title     = {The {R} Package {CDM} for Cognitive Diagnosis Models},
  journal   = {Journal of Statistical Software},
  volume    = {74},
  number    = {2},
  pages     = {1--24},
  year      = {2016},
  doi       = {10.18637/jss.v074.i02}
}

@article{paiva2023progpedia,
  title   = {{PROGpedia}: Collection of Source-Code Submitted to Introductory Programming Assignments},
  author  = {Paiva, Jos{\'e} Carlos and Leal, Jos{\'e} Paulo and Figueira, {\'A}lvaro},
  journal = {Data in Brief},
  volume  = {46},
  pages   = {108887},
  year    = {2023},
  doi     = {10.1016/j.dib.2023.108887}
}

@inproceedings{phung2025plan,
  title     = {Plan More, Debug Less: Applying Metacognitive Theory to {AI}-Assisted Programming Education},
  author    = {Phung, Tung and Choi, Heeryung and Wu, Mengyan and Singla, Adish and Brooks, Christopher},
  booktitle = {Artificial Intelligence in Education ({AIED} 2025)},
  series    = {Lecture Notes in Computer Science},
  publisher = {Springer Nature Switzerland},
  pages     = {3--17},
  year      = {2025},
  doi       = {10.1007/978-3-031-98414-3_1}
}

@misc{wang2024surveymodelscognitivediagnosis,
      title={A Survey of Models for Cognitive Diagnosis: New Developments and Future Directions}, 
      author={Fei Wang and Weibo Gao and Qi Liu and Jiatong Li and Guanhao Zhao and Zheng Zhang and Zhenya Huang and Mengxiao Zhu and Shijin Wang and Wei Tong and Enhong Chen},
      year={2024},
      eprint={2407.05458},
      archivePrefix={arXiv},
      primaryClass={cs.AI},
      url={https://arxiv.org/abs/2407.05458}, 
      doi= {10.48550/arXiv.2407.05458},     
}

@inproceedings{phung2023generative,
  author    = {Phung, Tung and P{\u{a}}durean, Victor-Alexandru and Cambronero, Jos{\'e} and Gulwani, Sumit and Kohn, Tobias and Majumdar, Rupak and Singla, Adish and Soares, Gustavo},
  title     = {Generative {AI} for programming education: Benchmarking {ChatGPT}, {GPT-4}, and human tutors},
  booktitle = {Proceedings of the 2023 {ACM} Conference on International Computing Education Research -- Volume 2 ({ICER} '23)},
  year      = {2023},
  pages     = {41--42},
  publisher = {ACM},
  doi       = {10.1145/3568812.3603476}
}

@inproceedings{hellas2023exploring,
  author    = {Hellas, Arto and Leinonen, Juho and Sarsa, Sami and
               Koutcheme, Charles and Kujanp{\"a}{\"a}, Lilja and Sorva, Juha},
  title     = {Exploring the Responses of Large Language Models to Beginner
               Programmers' Help Requests},
  booktitle = {Proceedings of the 2023 {ACM} Conference on International
               Computing Education Research -- Volume 1 ({ICER} '23)},
  pages     = {93--105},
  year      = {2023},
  publisher = {ACM},
  doi       = {10.1145/3568813.3600139}
}

@inproceedings{zhao2025cds,

  author    = {Zhao, Haokun and Han, Jinyi and Liang, Jiaqing and
               Xiao, Yanghua and Meng, Xiaojun and Wei, Jiansheng},
  title     = {{CDS}: Data Synthesis Method Guided by Cognitive Diagnosis Theory},
  booktitle = {Findings of the Association for Computational Linguistics:
               {ACL} 2025},

  pages     = {8370--8393},
  year      = {2025},

  address   = {Vienna, Austria},
  publisher = {Association for Computational Linguistics},

  doi       = {10.18653/v1/2025.findings-acl.439},

  url       = {https://aclanthology.org/2025.findings-acl.439/}
}

@inproceedings{Huang2023,
  title={Cognitive Diagnosis for Programming Domains},
  author={Yongfeng Huang and Kaiyuan Wang},
  year={2023},
  booktitle={Proceedings of the 2023 4th International Conference on Artificial Intelligence and Education (ICAIE 2023)},
  pages={153-163},
  issn={2589-4900},
  isbn={978-94-6463-242-2},
  url={https://doi.org/10.2991/978-94-6463-242-2_19},
  doi={10.2991/978-94-6463-242-2_19},
  publisher={Atlantis Press}
}

\end{document}